\documentclass[amsmath,amssymb,amsfonts,pre,aps,reprint,noeprint,superscriptaddress]{revtex4-2}
\usepackage{graphicx}
\usepackage{float}
\usepackage{bbm}
\usepackage{multirow}
\usepackage{subfigure}
\usepackage{calc}
\usepackage{bm}

\begin{document}

\title{Logarithmic divergent thermal conductivity in a one-dimensional nonacoustic nonlinear beam}

\author{Haojie Luo}
\affiliation{School of Physics and Key Laboratory of Quantum State Construction and Manipulation (Ministry of Education), Renmin University of China, Beijing 100872, China}
\author{Yanjiang Guo}
\affiliation{Institute of Theoretical Physics, Chinese Academy of Science, Beijing 100190, People's Republic of China}
\author{Wenjun Liu}
\affiliation{School of Physics and Key Laboratory of Quantum State Construction and Manipulation (Ministry of Education), Renmin University of China, Beijing 100872, China}
\author{Lei Wang}
\email{phywanglei@ruc.edu.cn}
\affiliation{School of Physics and Key Laboratory of Quantum State Construction and Manipulation (Ministry of Education), Renmin University of China, Beijing 100872, China}

\begin{abstract}
A general consensus has been reached for decades that heat conduction in a one-dimensional nonlinear lattice with three conserved quantities, energy, momentum, and stretch is anomalous,
and the thermal conductivity $\kappa$ diverges with system size $N$ by a power-law form, i.e., $\kappa \sim N^{\alpha}$, with $\alpha>0$.
In this work, energy transport in a lattice model that describes the vibration of a one-dimensional nonlinear discrete beam is studied.
The above three quantities are all conserved thus energy superdiffusion is expected and numerically confirmed.
However, sound mode does not exist in this model, and consequently the divergence of the thermal conductivity slows down from power law to a logarithmic type.
This finding can be understood by the divergence behavior of the phonon relaxation time in the long-wavelength limit.
Unexpected slow divergence of thermal conductivity measured experimentally in some low dimensional real materials can also be possibly attributed to this effect.
\end{abstract}

\maketitle

\section{Introduction} \label{Intro}

Heat conduction in macroscopic systems is generally described by the Fourier law, i.e.,
the stationary state heat current density $\vec j$ induced by a small temperature gradient satisfies: $\vec j=-\kappa \nabla T$,
where the thermal conductivity $\kappa$ is a constant independent of the system size.
Recently, in many low dimensional microscopic systems $\kappa$ has been found to diverge in the long length $L$ limit, i.e.,
$N^{\alpha}$, with $\alpha>0$~\cite{PhysRep.377.1,AdvPhys.57.457,FrontPhys.7.159}.
Nowadays, a general consensus has been reached that heat conduction in a one-dimensional (1D) system with three conserved quantities-energy, momentum, and stretch should be anomalous, i.e.,
the Fourier law is violated and the thermal conductivity $\kappa$ diverges in the thermodynamic limit.

However, considerable debate still surrounds the detailed divergence power exponent ${\alpha}$, even for
the simplest lattice, the 1D Fermi-Pasta-Ulam(FPU)-$\beta$ lattice whose interaction takes the simplest nonlinear form $V(x)=\frac{1}{2}x^2+\frac{\beta}{4} x^4$.
The renormalization group analysis predicts $\alpha=1/3$~\cite{PhysRevLett.89.200601} and it is supported by a large scale nonequilibrium simulation for $N$ up to 65536~\cite{PhysRevLett.98.184301}.
The nonlinear fluctuating hydrodynamic (NFH) theory~\cite{PhysRevLett.108.180601,PhysRevLett.111.230601,JStatPhys.154.1191} suggests $\alpha=1/2$ for general cases with symmetric interactions only.
The mode-coupling theories~\cite{PhysRevE.73.060201,JStatMech.2007.P02007,EurPhysJSpecialTopics.146.21} and the Peierls-Boltzmann theory~\cite{PhysRevE.68.056124} suggest $\alpha=0.4$.
Such a value has been numerically supported via both equilibrium and nonequilibrium simulations~\cite{EurophysLett.93.54002}.
Very recently a very large scale nonequilibrium simulation for $N$ up to $2^{24}=16777216$ has further reconfirmed it~\cite{JPhysSocJpn.93.053001}.

The NFH theory predicts
heat and sound modes for a system with the three conserved
quantities~\cite{PhysRevLett.108.180601,PhysRevLett.111.230601,JStatPhys.154.1191}.
The nonlinear interactions among these modes are
believed to be responsible for the universal anomalous transport
behavior. However, it should be emphasized that the above theoretical
descriptions generally rely on a key factor, the existence
of sound modes with a nonzero velocity. Under this
condition, the hydrodynamic modes can be clearly decomposed into sound modes and a heat mode, which asymptotically
decouple in long time limit. It is precisely this mode structure and their
nonlinear couplings that determine the universal anomalous transport
behavior in the systems. If this key factor is absent,
for instance when the sound velocity vanishes, the standard mode
decomposition and the associated transport mechanisms may be fundamentally altered,
thereby challenging the applicability of the existing theoretical frameworks.

In the present work, we study a 1D lattice that describes a discrete nonlinear beam, in which only shear interactions are considered.
In such a lattice, although the above mentioned three quantities are still conserved, the absence of tension interactions leads to a vanishing sound velocity.
We perform extensive equilibrium and nonequilibrium molecular
dynamics simulations to investigate heat transport in this model and
analyze its scaling behavior.
Our results show that, in contrast to the
commonly observed power-law divergence, the thermal conductivity
exhibits a clear logarithmic divergence, i.e., $\kappa \sim \ln N $.
This suggests that systems with conserved three quantities but vanishing
sound velocity may belong to a distinct universality class of thermal transport.
To further understand the findings, we analyze the phonon relaxation time $\tau$ within a self-consistent
phonon framework. The obtained scaling behavior differs significantly
from that in the conventional FPU models, providing a microscopic
explanation for the observed logarithmic divergence.

The rest of the paper is organized as follows.
In Sec.~\ref{Models}, the lattice model that describes the discrete beam is introduced.
In Sec.~\ref{simuana}, we present the numerical simulations and analyze for heat transport in the lattices.
A summary and discussion are provided in Sec.~\ref{Summary}.

\section{The lattice model of a one-dimensional discrete beam} \label{Models}

In a beam with shear forces, the strain potential energy density for small vibrations is proportional to the square of the local curvature.
The Hamiltonian density reads
\begin{align} \label{eq:Hconbeam}
  \mathcal{H}=\frac12 (\frac{\partial y}{\partial t})^2 +  \frac12 (\frac{\partial^2 y}{\partial x^2})^2.
\end{align}
Here the mass density, the cross sectional area, the elastic modulus, and the moment of inertia have all been set to unities.
The dynamics of the vibration is thus described by the partial differential equation
\begin{align} \label{eq:dyconbeam}
    \frac{\partial^2 y}{\partial t^2}+\frac{\partial^4 y}{\partial x^4}=0.
\end{align}

We study the discrete model of the beam~\cite{AdvAcousVib.2017.4740851} whose Hamiltonian is the discrete version of Eq.~(\ref{eq:Hconbeam}), i.e.,
\begin{align} \label{eq:Hbeam}
  H=  \sum_i \left[\frac12 \dot q_i^2 + V(\Delta_{i+1}-\Delta_{i}) \right],
\end{align}
where $\Delta_i \equiv q_i-q_{i-1}$. In the small vibration limit, the potential energy takes the harmonic form, i.e., $V(x)=\frac12x^2$.
The dispersion relation of the system follows~\cite{ArchRationalMechAnal.223.95}
\begin{align} \label{eq:LinearDR}
  \omega_k =2\sqrt{4\sin^2\frac{k}{2}-\sin^2k}
  =2 (1-\cos k),
\end{align}
and correspondingly the sound velocity
\begin{align}
    v_s \equiv \lim_{k \rightarrow 0}v_k \equiv \lim_{k \rightarrow 0}\frac{d\omega_k}{d k}
    =\lim_{k \rightarrow 0}2\sin k=0.
\end{align}
A little counterintuitively, although the system is momentum conserving, no sound mode is present.
In Appendix.~\ref{svoftc}, we prove that $v_s$ must be positive in any homogeneous lattice with tension interactions.
It has been recently suggested that with random exchanges of momenta, the energy transport is normal in such a harmonic lattice,
and it is thus claimed that the nonvanishing speed of sound is a necessary condition for the superdiffusion of the thermal energy~\cite{ArchRationalMechAnal.223.95}.
Based on the mode-coupling theory, normal diffusion was also speculated in another model with zero sound velocity~\cite{PhysRevE.72.031202}.

When the vibrations are not small, nonlinear effects should be taken into account.
Then the anharmonic form $V(x)=\frac12x^2 +\frac14 x^4$ might be the simplest extension.
In the strong nonlinearity limit, the potential reduces to a purely quartic (PQ) form, i.e., $V(x)=\frac14 x^4$.
The dynamics of the systems is governed by
\begin{align} \label{eq:dynamics}
  \ddot q_i=-F(D_{i-1})+2F(D_{i})-F(D_{i+1}),
\end{align}
where $D_i \equiv \Delta_{i+1}-\Delta_{i} = q_{i+1} - 2 q_i + q_{i-1}$. $F(x) \equiv \frac{dV(x)}{dx}=x$, $x+x^3$, and $x^3$ for
the above there cases, linear, nonlinear, and purely quartic, respectively.

\section{Simulations and analyses} \label{simuana}

In this section, we perform various simulations for the lattices.
An embedded Runge-Kutta-Nystrom algorithm of orders 8(6)~\cite{IMAJNA.7.423} and a 5th-order Runge-Kutta-Butcher algorithm~\cite{butcher1993} are applied
for the equilibrium and nonequilibrium simulations, respectively. The time stepsize is fixed to $\Delta t=0.01$.

\subsection{Propagator of the energy diffusion} \label{EEcorr}

\begin{figure}[htbp]
  \includegraphics[width=0.95\columnwidth]{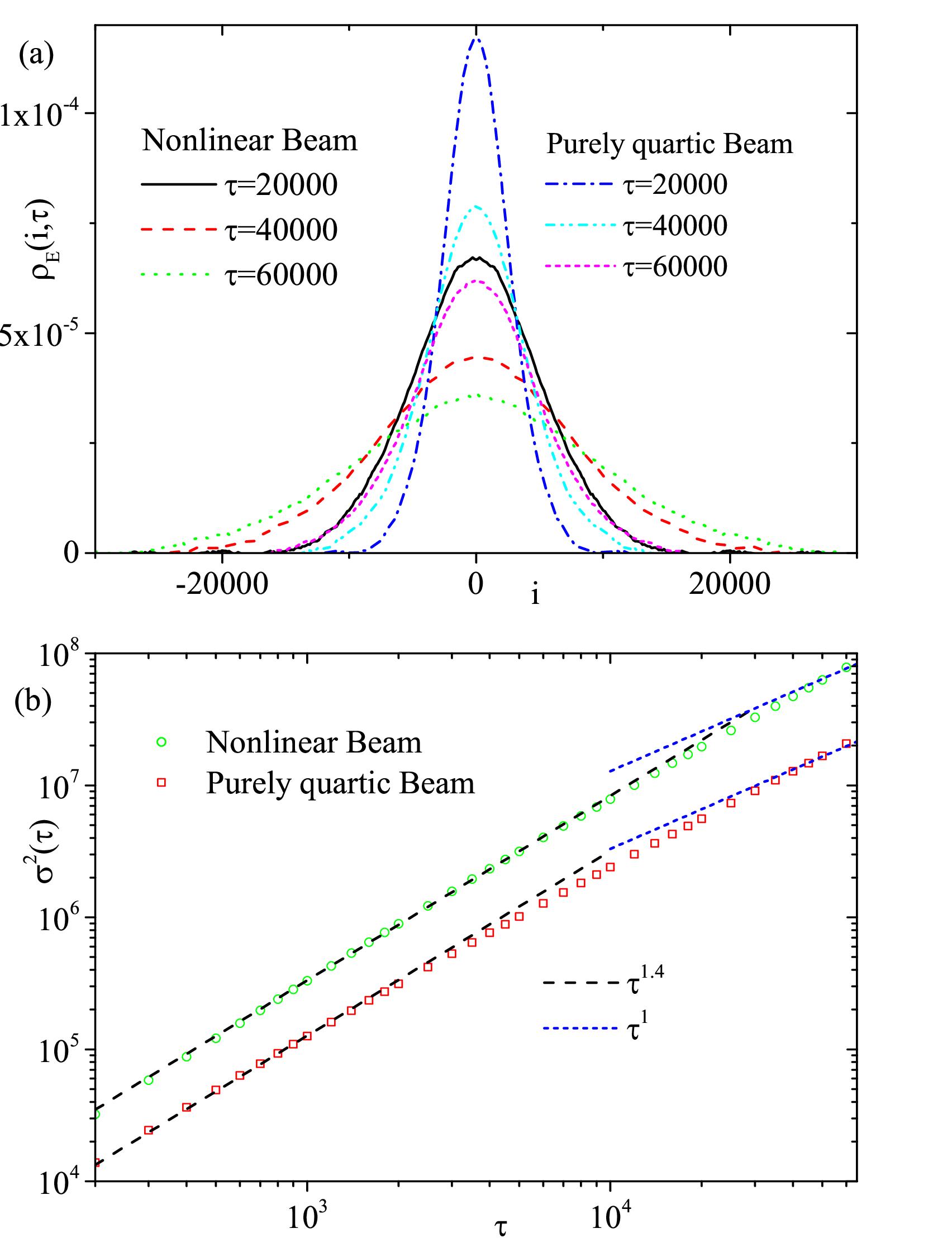}
  \caption{\label{fig:EEcorr} (a) $\rho_{\rm E}(i,\tau)$ for various time lag $\tau$. No sound mode is observed.
            (b) $\sigma^2(\tau)$ versus time lag $\tau$ for the two lattices.
              In the short $\tau$ regime, $\sigma^2(\tau)$ follows $\tau^{1.4}$ quite well.
              The growth slows down in the longer $\tau$ regime.
              However, to conclude a linear growth in the long $\tau$ limit is still not convincing.
            }
\end{figure}

First, we study the energy diffusion process in this lattice.
The recently proposed NFH theory~\cite{PhysRevLett.108.180601,PhysRevLett.111.230601,JStatPhys.154.1191,PhysRevE.90.012124}
expects that the diffusion propagator
\footnote{The propagator, also known as the Green's function, denotes the solution of the diffusion equation for the delta function type initial condition.}
of a 1D system with three conserved quantities-energy, momentum, and stretch-consists of a bell-shaped central heat mode and two sound modes moving out in opposite directions with a constant sound speed $v_s$.
In Ref.~\cite{PhysRevLett.96.140602}, the energy fluctuation spatiotemporal correlation function in an equilibrium state is proposed to characterize the diffusion propagator.
The correlation function reads
\begin{align}
  C_{\rm EE}(i,\tau) \equiv \langle\Delta E_i(t+\tau)\Delta E_0(t)\rangle_t,
\end{align}
where $\Delta E_i(t)\equiv E_i(t)-\langle E_i\rangle$ denotes the local excess energy,
and the local energy
\begin{align} \label{eq:localenergy}
  E_i \equiv \frac12 \dot q_i^2 + V(\Delta_{i+1}-\Delta_{i}).
\end{align}
Compared with the canonical ensembles which were originally applied~\cite{PhysRevLett.96.140602},
it is much more convenient to perform the simulations in microcanonical ensembles with periodic boundary condition
and fixed energy density which corresponds to the desired temperature $T$~\cite{PhysRevE.87.032153,PhysRevE.91.062130}.
In such a case, $\langle E_i\rangle$ is independent of the particle label $i$ and simply equals the global average energy $\langle E\rangle$.
In a microcanonical simulation, the total energy conservation induces a constant negative correlation between any pair of particles and
such an inherent correlation should be removed~\cite{PhysRevE.87.032153}.
To do so, we define the rescaled local energy correlation function
\begin{align}
  \rho_{\rm E}(i,\tau) \equiv \frac{C_{\rm EE}(i,\tau)}{C_{\rm EE}(-1,0)+C_{\rm EE}(0,0)+C_{\rm EE}(1,0)}+\frac1{N-3}.
\label{eq:EEcorr}
\end{align}
The accuracy of the algorithm that we applied for the equilibrium simulations here and in the Secs.~\ref{GK} and \ref{tau} is so high that the relative
energy change induced by the long-term integration is typically only $10^{-10}$ degree of magnitude.
$\rho_{\rm E}(i,\tau)$ for various $\tau$ is plotted in Fig.~\ref{fig:EEcorr}(a).
Each average is carried over about $6\times10^6$ time steps.
No sound mode is present, which is consistent with the vanishing sound speed $v_s$.

The mean square displacement (MSD) of the diffusion propagator reads
\begin{align} \label{eq:EEcorrx2}
  \sigma^2(\tau) \equiv \sum_i \rho_{\rm E}(i,\tau)i^2.
\end{align}
$\sigma^2(\tau)$ versus $\tau$ is plotted in Fig.~\ref{fig:EEcorr}(b).
In a short $\tau$ regime around $10^3$, $\sigma^2(\tau)$ follows a power-law growth, i.e., $\sigma^2(\tau) \sim \tau^{1.4}$ quite well.
In the long $\tau$ regime $\tau>10^4$, the growth slows down.
However, it is far from convincing to conclude that it approaches a linear one, i.e., $\sigma^2(\tau) \sim \tau^{1}$.
Furthermore, even if the ending slopes approaching 1, a normal diffusion is not necessarily correct since critical (slower than any power law) superdiffusion is still possible.

\subsection{Heat current correlation and equilibrium calculation of the thermal conductivity}  \label{GK}

\begin{figure}[htbp]
  \includegraphics[width=0.95\columnwidth]{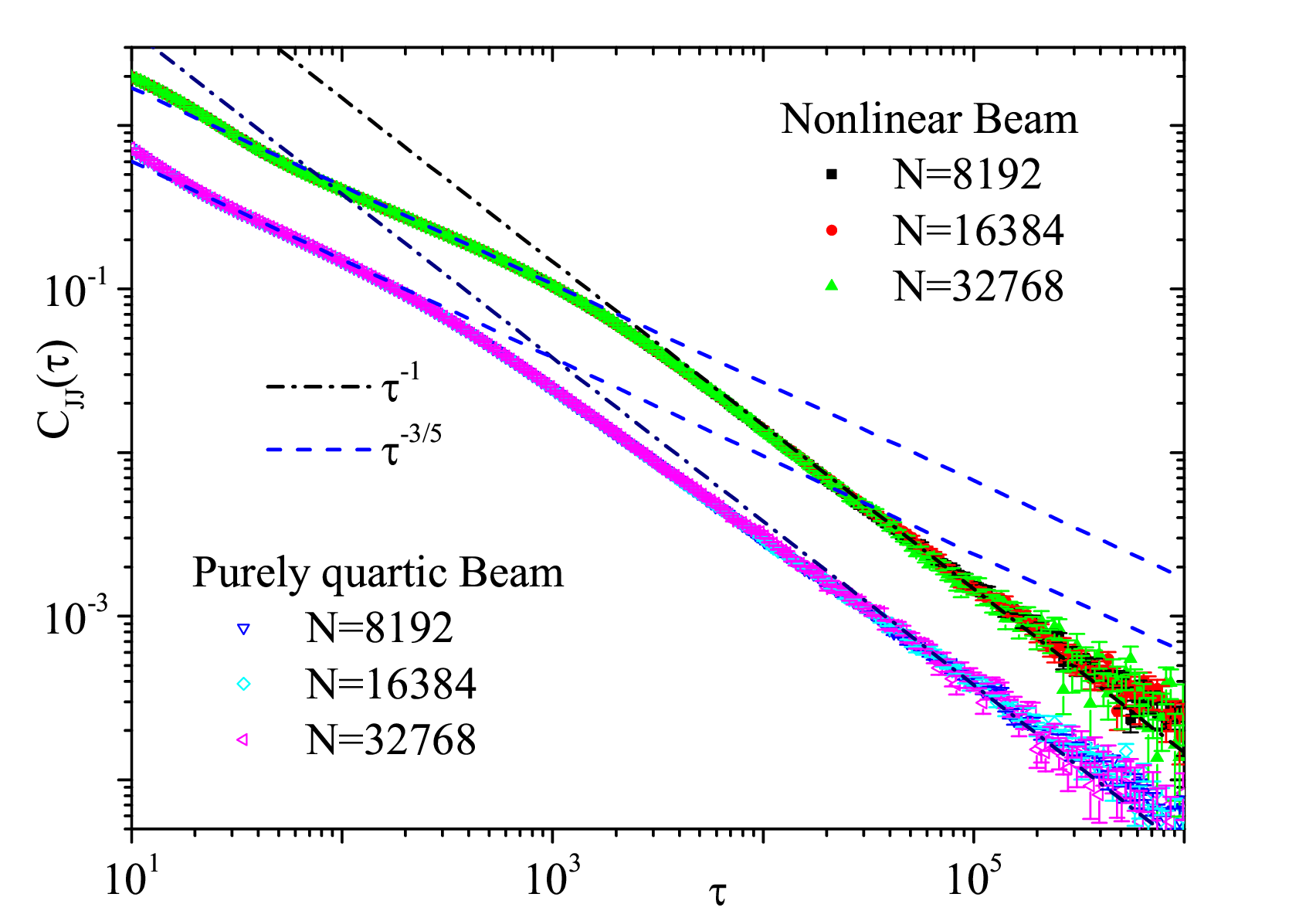}
  \caption{\label{fig:CJJ} $C_{JJ}(\tau)$ for the two types of beams with various particle number $N$.
  Data binning over contiguous $\tau$ regimes has been performed in order to reduce statistical fluctuations.
  An asymptotic decay of $C_{JJ}(\tau)$ faster than $\tau^{-1}$, which indicates a normal heat conduction, is highly unlikely.
   }
\end{figure}

To identify the possible slow divergence, we need to calculate the correlation of global heat current in an equilibrium state.
The rescaled heat current correlation function reads
\begin{align}
C_{JJ}(\tau)\equiv\lim_{N\rightarrow\infty}\frac1{k_{\rm B}T^2N}\langle J(t)J(t+\tau)\rangle_t,
\end{align}
where $N$ denotes the size of the system for the numerical simulation and
the Boltzmann constant $k_{\rm B}$ is always set to unity.
The global heat current $J\equiv \sum_i j_i$, where the local heat current
\begin{align}
j_{i} &= \dot{q}_{i+1} F(D_i)- \dot{q}_i F(D_{i+1}) .
\end{align}
Such a definition is consistent with the definition of local energy Eq.~(\ref{eq:localenergy}), i.e.,
the continuity equation $\dot E_i=j_{i-1}-j_{i}$ is satisfied~\cite{PhysRep.377.1}.
$C_{JJ}(\tau)$ versus time lag $\tau$ is plotted in Fig.~\ref{fig:CJJ}.
Consequently, in a regime around $10^2$, the decays basically follow $\tau^{-3/5}$,
which is similar to the case for the 1D FPU-${\beta}$ lattice~\cite{EurophysLett.93.54002} and purely quartic lattice~\cite{PhysRevE.91.012110}.
In even long $\tau$ regime, however, the decays speed up and reach asymptotically $\tau^{-1}$.
The average for the longest lattice $N=32768$ is carried over more than $5\times10^{11}$ time steps.

The Green-Kubo formula~\cite{GREENKUBO} is an efficient way of determining the thermal conductivity via calculating the above correlation, i.e,.
$\kappa_{\rm GK} \equiv \int_0^{\infty} C_{JJ}(\tau') d\tau'$.  The subscript `GK' denotes that the calculation is based on the Green-Kubo formula.
When this integral diverges, $\kappa_{\rm GK}$ also diverges in the thermodynamic limit.
In such a case, to determine the length-$N$-dependent thermal conductivity,
the upper limit of the integral should be replaced by a $N$-dependent finite value, i.e.,
\begin{align}\label{eq:GKL}
 \kappa_{\rm GK}(N) \equiv \int_0^{\tau_N} C_{JJ}(\tau') d\tau',
\end{align}
with
\begin{align} \label{eq:tauN}
\tau_N \sim \frac N{v_s},
\end{align}
 where $v_s$ denotes the sound speed~\cite{PhysRep.377.1,AdvPhys.57.457}.
Therefore, when $C_{JJ}(\tau) \sim\tau^{-\beta}$ with $\beta<1$, then $\kappa_{\rm GK}(N)$ diverges as $\kappa_{\rm GK}(N)\sim N^\alpha$, with $\alpha=1-\beta$;
and when $\beta=1$, $\kappa_{\rm GK}(N)$ diverges logarithmically.
When sound mode does not exist, however, the relation Eq.~(\ref{eq:tauN}) is not necessarily correct.
In a recently reported quasi 2D model with random momentum exchange~\cite{PhysRevLett.119.110602}, $\beta=0.75$ but $\alpha=0.375$.
For 1D $\beta=0.5$~\cite{PhysRevLett.96.204303,CommunMathPhys.287.67}.
Therefore, a direct calculation of thermal conductivity via nonequilibrium method is still necessary.

\begin{figure}[htbp]
  \includegraphics[width=0.95\columnwidth]{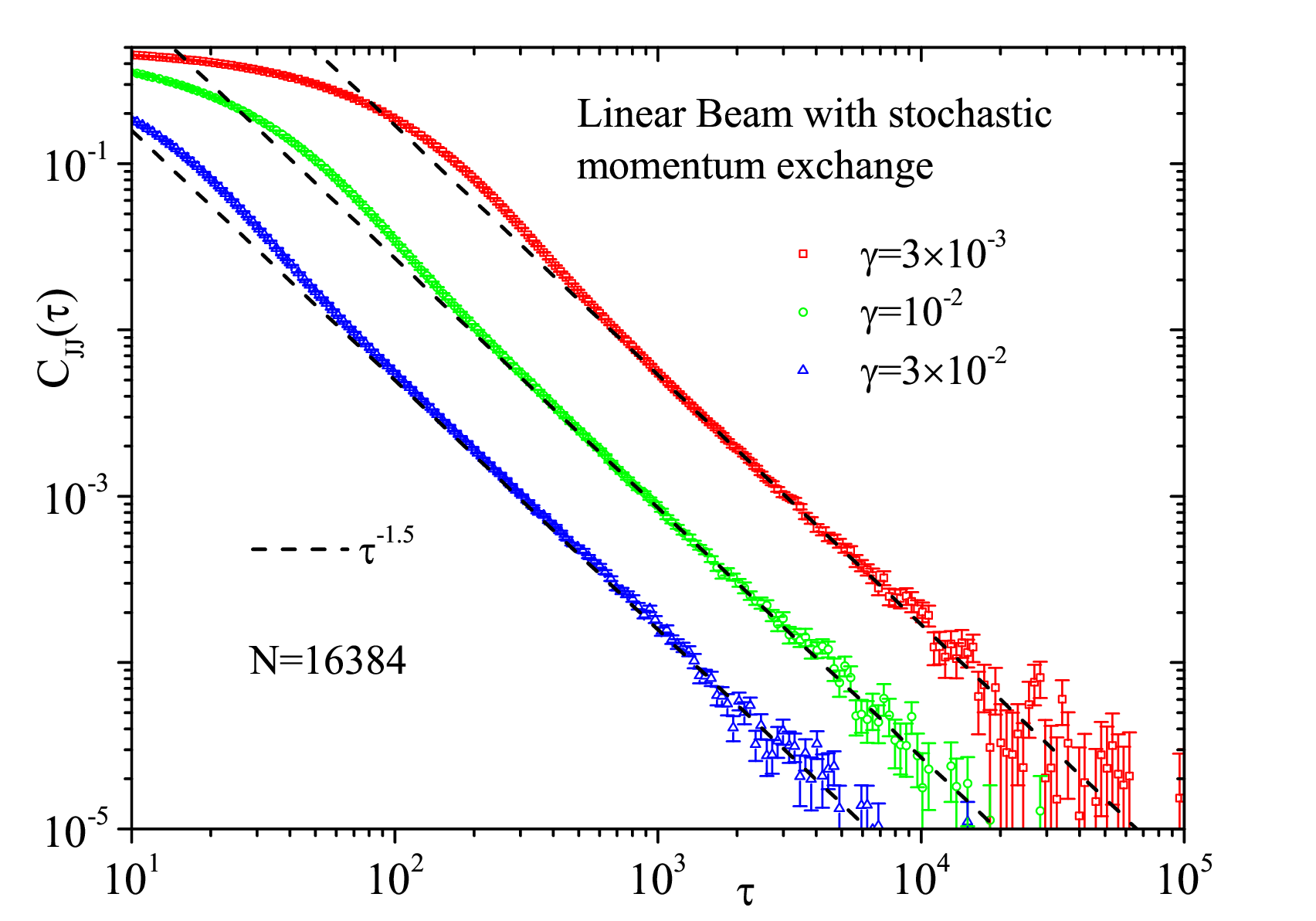}
  \caption{\label{fig:LinearBeamJJ} $C_{JJ}(\tau)$ for the linear beam with stochastic momentum exchange for various strength $\gamma$.
  Data binning over contiguous $\tau$ regimes has been performed in order to reduce statistical fluctuations.
  The decay of $C_{JJ}(\tau)$ in the large $\tau$ limit follows $\tau^{-1.5}$ quite well, indicating a normal heat conduction.
   }
\end{figure}

As a comparison, we have also simulated a linear beam with stochastic momentum exchange between neighboring particles~\cite{ArchRationalMechAnal.223.95}.
In such a lattice, total energy and momentum keep conserved.
It is shown in Fig.~\ref{fig:LinearBeamJJ} that in the long $\tau$ limit $C_{JJ}(\tau)$ follows a $\tau^{-1.5}$ decay,
which agrees with the expectation of normal thermal conductivity in Ref.~\cite{ArchRationalMechAnal.223.95}.
The notably-faster decay implies an entirely different physical mechanism, which deserves further study.

\subsection{Nonequilibrium calculation of the thermal conductivity}

To determine the thermal conductivity directly via the nonequilibrium heat bath method, hinged boundary conditions, i.e., $q_0=q_{N+1}=0$ are applied.
Two Langevin heat baths with different temperatures $T_L=1.1$ and $T_R=0.9$ are coupled to the two ends of the lattice with $N$ particles.
The thermal conductivity $\kappa_{\rm NE}$ is then defined as,
\begin{align}
\kappa_{\rm NE}\equiv -\frac {J}{\nabla T},
\end{align}
where$\nabla T$ and $J$ denote the temperature gradient and the heat current.
The subscript `NE' denotes that the calculation is based on the nonequilibrium method.
The temperature gradient $\nabla T$ is calculated by linear least squares
fitting of the temperature profile in the central region, which greatly reduces the boundary effects thus we are able to see the asymptotic behaviors in a relatively short system size scale.

\begin{figure}[htbp]
  \includegraphics[width=0.95\columnwidth]{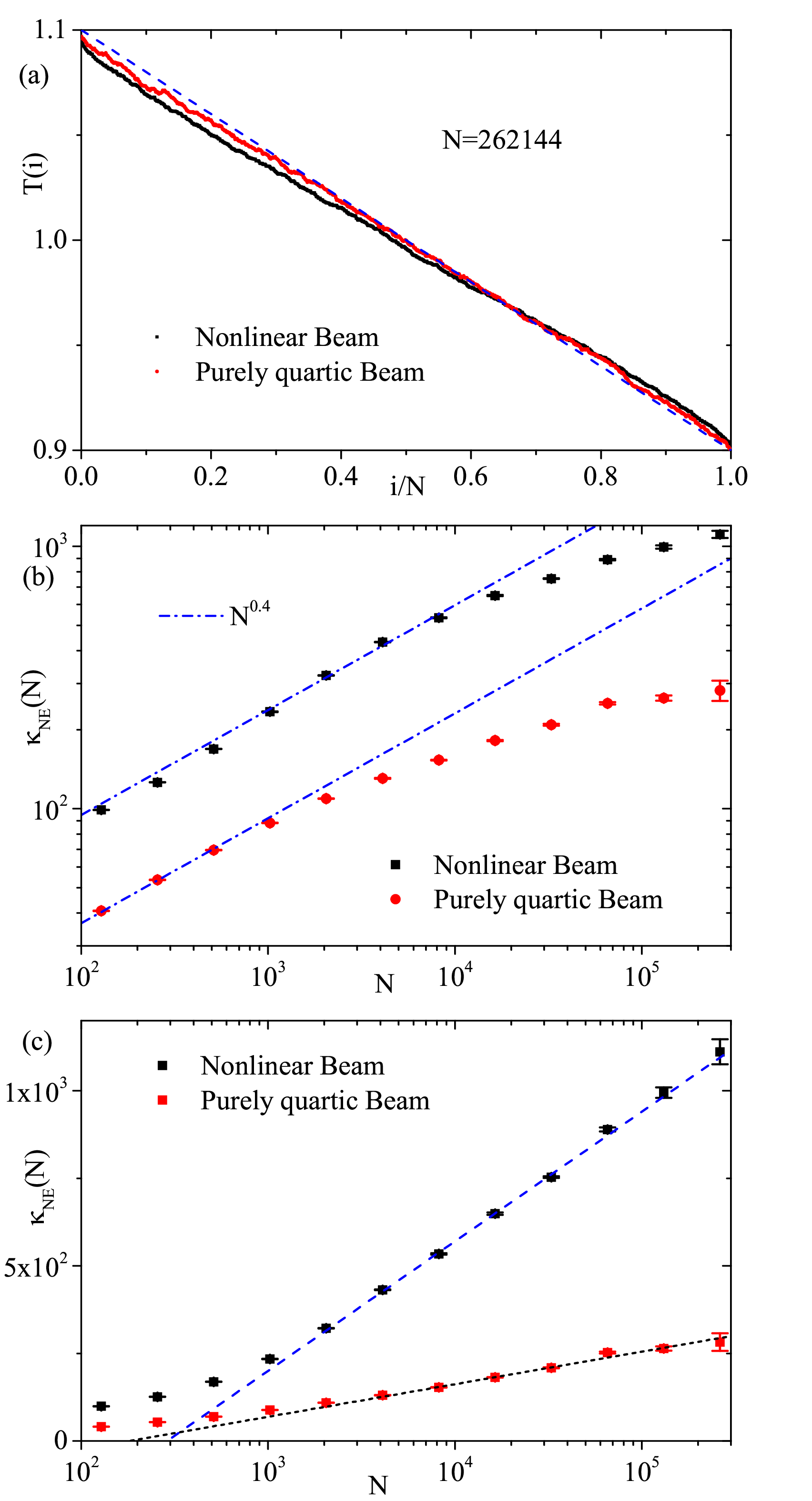}
  \caption{\label{fig:kappaNE} (a) Temperature profiles for $N=262144$. By comparing them with the straight line, a slight nonlinearity can be noted.
  (b) $\kappa_{\rm NE}(N)$ versus $N$ in double logarithmic scale. No tendency of convergence can be confirmed.
  (c) $\kappa_{\rm NE}(N)$ versus $N$ in single logarithmic scale. The linear dependence in the large $N$ regime strongly implies a logarithmic divergence.
  }
\end{figure}

The simulations have been performed long enough. We have confirmed that the
local heat currents and local temperatures along the lattices become time- and site- independent.
The temperature profiles for the two lattices with the longest $N=262144$ are plotted in Fig.~\ref{fig:kappaNE}(a).
The average for the lattices with this length is carried over nearly $5\times10^9$ time steps.
A slight nonlinearity can be noted, which implies a slightly divergent thermal conductivity.
$\kappa_{\rm NE}$ versus length $N$ is plotted in double logarithmic scale in Fig.~\ref{fig:kappaNE}(b).
In the short length regime $N<10^4$, $\kappa_{\rm NE}(N)\sim N^{0.4}$ quite well, which is consistent with the $\tau^{-3/5}$ decay of $C_{JJ}(\tau)$ in the short $\tau$ regime.
For even longer lengths, the growth slows down apparently.
However, convergence is highly unlikely.
In contrast, in the long $N$ regime, $\kappa_{\rm NE}$ fits well a straight line in single logarithmic scale, see Fig.~\ref{fig:kappaNE}(c),
which is consistent with the expectation of logarithmic divergence.
Compared with the equilibrium calculation, to observed the crossover and true asymptotic behavior via the direct nonequilibrium calculation is much more difficult,
if not even impossible, due to the unaffordable cost of computational resources~\cite{PhysRevE.88.052112}.

\subsection{dispersion relation and phonon relaxation time} \label{tau}

\begin{figure}[htbp]
  \includegraphics[width=0.95\columnwidth]{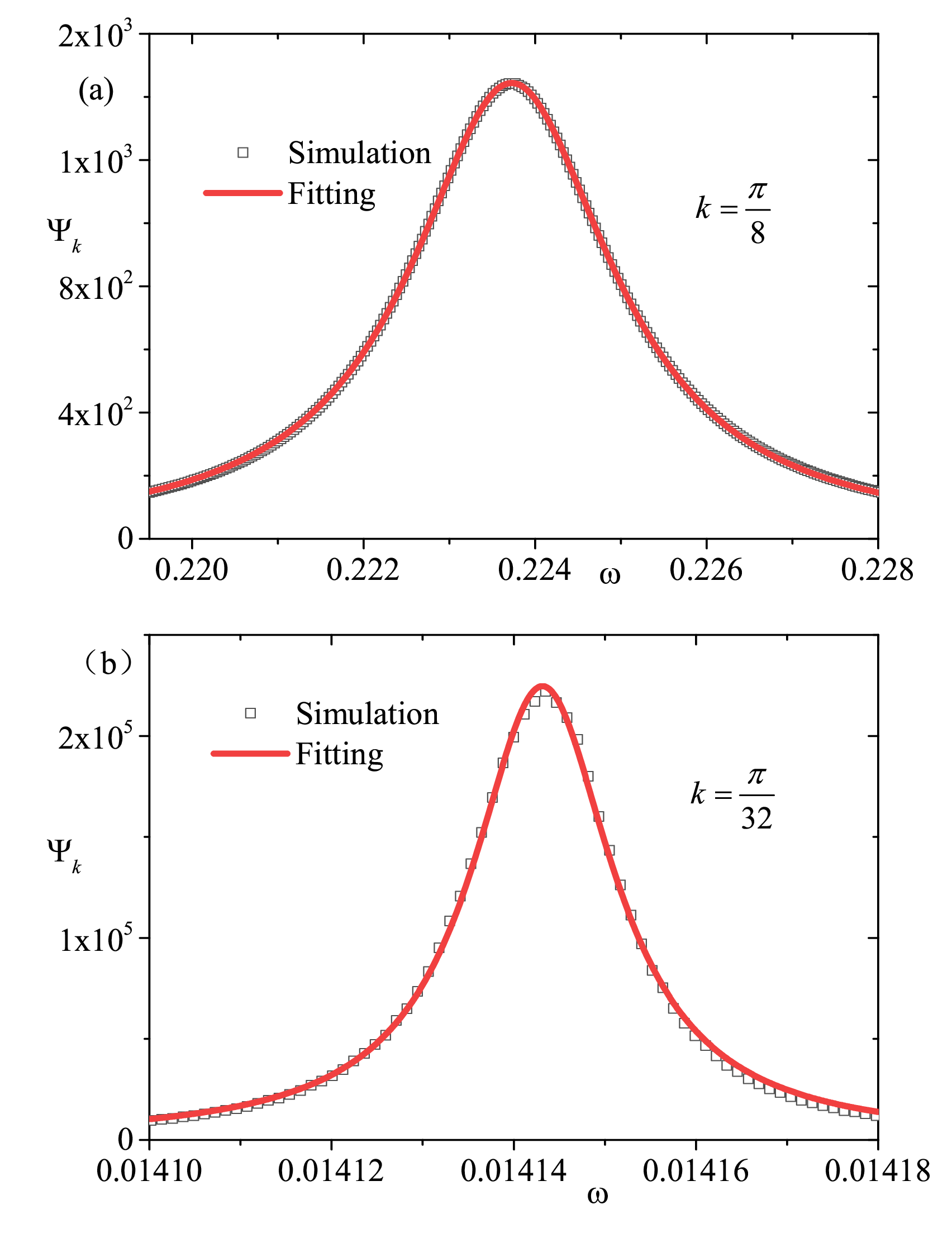}
  \caption{\label{fig:k9k33} Power spectra of the phonons (symbols) and their Lorentzian fitting (curves) for (a) $k=\pi/8$ and (b) $k=\pi/32$.
  }
\end{figure}

To understand the observed logarithmic divergent thermal conductivity, we calculate the dispersion relation and phonon relaxation time of the system.
The canonical momentum $P_k(t)$ can be obtained from the momentum $p_n$ of the particles via a canonical transformation, i.e.,
\begin{align}
   P_k(t) = \frac{1}{\sqrt{N}} \sum_{j=1}^N p_j(t) e^{-ikn}.
\end{align}
The power spectrum $\Psi_k(\omega)$ of a given phonon mode
is defined as the square of the modulus of the Fourier Transform of $P_k(t)$~\cite{ChinPhysLett.38.044401}, i.e.,
\begin{align}
\Psi_k(\omega)=\left|\int_{-\infty}^{\infty}P_k(t)e^{-i\omega t}dt\right|^2.
\end{align}
To calculate $\Psi_k(\omega)$, a time series of $P_k(t)$ with length $2^{30}$ in an equilibrium state is prepared.
Then a Fast Fourier Transform (FFT) is performed.
The final average is carried over about 8000 such time series.
According to the Wiener-Khinchin theorem, the power spectral can be expressed equivalently by the correlations of $P_k(t)$ as
$\Psi_k(\omega)=\int_{-\infty}^{\infty}\langle P_k(t)P_{-k}(0)\rangle e^{-i\omega t}dt.$
In a linear lattice, the peaks of these power spectra
are $\delta$-functions, whereas in a nonlinear
lattice they follow the solution of a damped oscillator, i.e., a Lorentzian function~\cite{PhysRevB.81.081411,*PhysRevB.90.039901,*PhysRevB.91.239905}
\begin{align}
\Psi_k(\omega)=\frac{A_k}{(\omega-\tilde{\omega}_k)^2+\Gamma_k^2},
\end{align}
and $\Gamma_k$ determines the phonon relaxation time $\tau_k $ by
\begin{align}
\tau_k = \frac{1}{2\Gamma_k}.
\end{align}
The numerically calculated $\Psi_k(\omega)$ and their fitting
results for $k=\pi/8$ and $k = \pi/32$ are
plotted in Fig.~\ref{fig:k9k33}(a) and \ref{fig:k9k33}(b), respectively. The agreement is quite well.

\begin{figure}[htbp]
  \includegraphics[width=0.95\columnwidth]{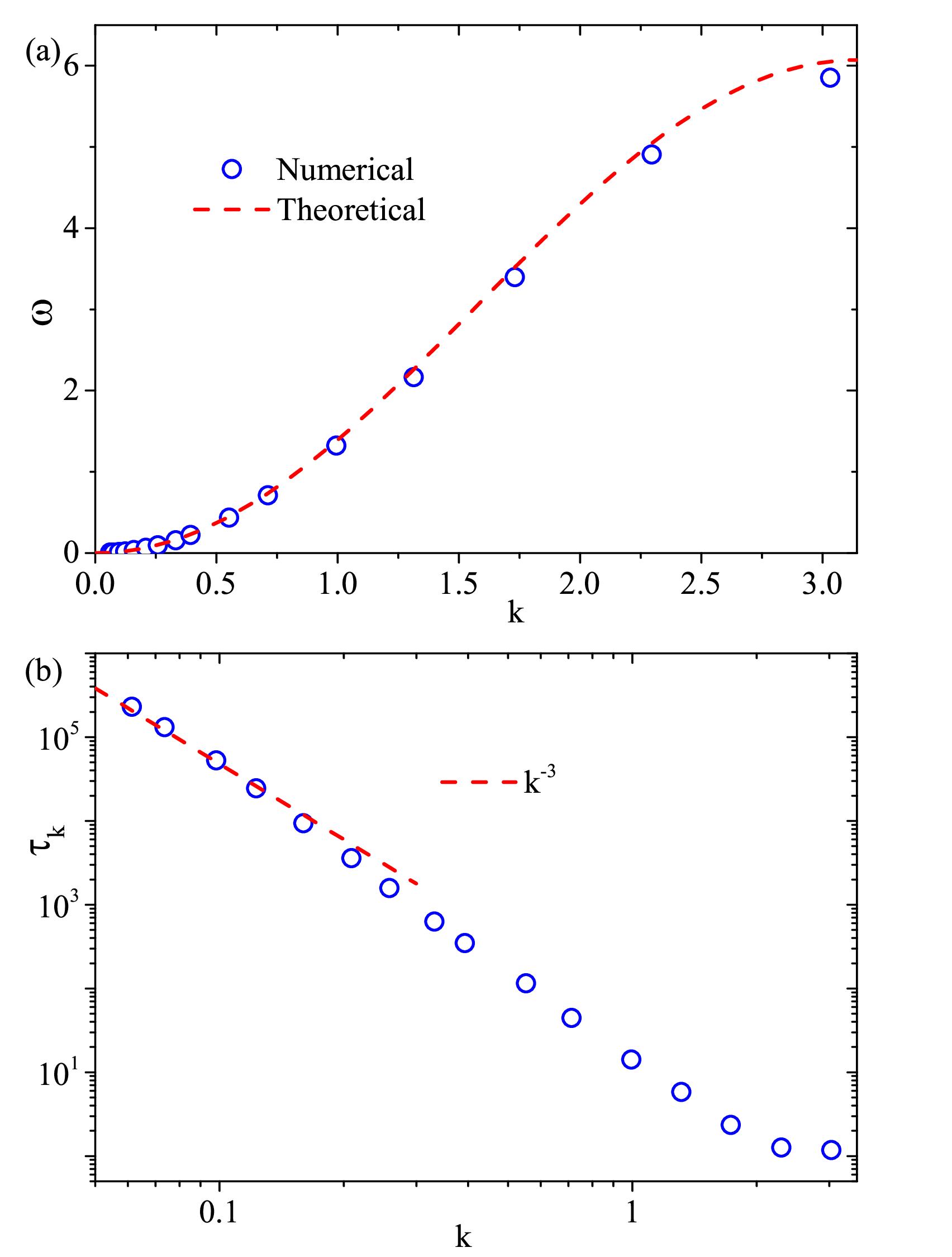}
  \caption{\label{fig:DRPRT} (a) Dispersion relation $\tilde{\omega}_k$ of the nonlinear beam.
  The theoretical expectations (curve) agree with the numerical calculation (symbols) quite well, despite some slight overestimation.
  (b) Phonon relaxation time $\tau_k$ versus $k$. It follows $k^{-3}$ quite well in the small $k$ limit.}
\end{figure}

An analytical estimation of the dispersion relations has been
worked out for a nonlinear lattice based on the
self-consistent phonon theory~\cite{PhysRevE.47.684,PhysRevE.78.061103},
which can be directly applied to this anharmonic beam. Namely,
\begin{align}
\tilde{\omega}_k= \eta \omega_k,
\end{align}
where $\eta$ denotes the renormalization coefficient and $\omega_k$ denotes the dispersion relation of the linear beam, which is shown in Eq.~(\ref{eq:LinearDR}).
For the anharmonic case, i.e,  $V(x)=\frac12x^2 +\frac14 x^4$,
\begin{align} \label{renomalDR}
\eta = \sqrt{\frac{1+\sqrt{1+12 T}}{2}}.
\end{align}
Interestingly, the basis vectors corresponding to self-consistent
phonons remains unchanged~\cite{PhysRevE.47.684,PhysRevE.74.060101,PhysRevE.78.061103}.
A detailed derivation can be found in Appendix.~\ref{effph}. Good agreement with the
numerical simulations can be observed in Fig.~\ref{fig:DRPRT}(a).
Not surprisingly, a slight overestimation is observed.
From this, the group velocity for a certain wave vector $k$ in the nonlinear lattice can be derived as
\begin{align}
\tilde{v}_k = \frac{d\tilde{\omega}_{k}}{d k} = \eta \frac{d\omega_{k}}{d k}= 2 \eta \sin k.
\end{align}
As $k \to 0$, the sound velocity
\begin{align} \label{eq:vk}
\tilde{v}_k \propto k.
\end{align}

As for the phonon relaxation time $\tau_k$, numerically obtained values follow a power-law divergence
\begin{align} \label{eq:tk}
\tau_k \propto k^{-3}
\end{align}
quite well in the small $k$ limit, see Fig.~\ref{fig:DRPRT}(b).
Such a divergence is significantly faster than the $k^{-1.7}$ divergence which is previously observed
in the FPU-$\beta$ lattice~\cite{PhysRevB.90.174304,PhysRevE.95.042138,ChinPhysLett.38.044401}.
The faster divergence can be understood by the decay of $\tilde{v}_k$ in the small $k$ limit.
The long-wavelength phonons tend to stay rather than move.
The possibility that the phonons meet and collide with each other is thus largely reduced, which benefits the survival of them.

Consider the Debye formula of thermal conductivity, since in a lattice with $N$ particles and periodic boundary condition,
the nonzero wave vector $k$ takes value from $\frac{2\pi}{N}$ to $2\pi$~\cite{AIPAdvances.2.041408,EurophysLett.75.49},
\begin{align} \label{eq:kappa}
\kappa = \int_{\frac{2\pi}{N}}^{2\pi} c_k v_k^2 \tau_k  dk.
\end{align}
Since the specific heat $c_k$ is basically $k$ independent and suppose up to a $N$-independent value $k_c$ the Eqs.~(\ref{eq:vk}) and (\ref{eq:tk}) hold,
then the Eq.~(\ref{eq:kappa}) can be separated into two parts,
\begin{align} \label{eq:kappa2}
\kappa = \int_{\frac{2\pi}{N}}^{k_c} c_k v_k^2 \tau_k  dk + \int_{k_c}^{2\pi} c_k v_k^2 \tau_k dk.
\end{align}
In the large $N$ limit, the latter term converges thus the former term dominates.
Therefore, the size-$N$-dependent thermal conductivity
\begin{align}
\kappa(N) \propto \int_{\frac{2\pi}{N}}^{k_c} k^{-1} dk = \ln {k_c} - \ln \frac{2\pi}{N} \sim \ln N.
\end{align}
The observed logarithmic divergent thermal conductivity in this beam model is thus naturally explained.

\section{Summary and Discussions} \label{Summary}

To summarize, a 1D lattice model that describes the motion of a 1D nonlinear discrete beam is studied.
In such a lattice, the tension interactions are ignored and the shear interactions are considered instead.
Numerical simulations reveal that in short lattice length $N$ regime, the thermal conductivity $\kappa$ exhibits a power-law divergence quite well;
while in the large $N$ regime the growth of $\kappa$ apparently slows down and
logarithmic divergence is confirmed in various aspects.
The decisive evidence is the $-1$ power-law decay of heat current correlation.
Previously, logarithmic divergent thermal conductivity is expected~\cite{PhysRep.377.1,AdvPhys.57.457,FrontPhys.7.159}
and numerically observed~\cite{PhysRevE.86.040101} only in 2D nonlinear momentum-conserving lattices.
To understand such a finding, we calculate the phonon mean lifetime $\tau$. In the small wave vector $k$ limit, $\tau_k \propto k^{-3}$.
According to the Debye formula of thermal conductivity, the logarithmic divergence is explained.

In this beam model, the speed of sound vanishes, i.e., there is no sound mode.
Such a no-sound-mode superdiffusion has been reported in a model with a magnetic field that breaks time-reversal symmetry and total momentum conservation~\cite{PhysRevLett.119.110602}.
In this model, however, the total momentum conservation is hold.
This straightforwardly questions the long-held consensus that, in a 1D momentum-conserving lattice, thermal conductivity follows a power-law divergence.

In recent years, a large number of low-dimensional materials have been manufactured successfully.
Noticeable discrepancies have been revealed in the experimental measuring
of their thermal conductivity~\cite{AcsNano.12.11928,PhysRevLett.118.135901}.
The growth of the measured values either looks convergent,
or follows a pattern of power law but with an apparently lower power
exponent than its theoretical expectation~\cite{JChemPhys.123.114714,NanoToday.5.85,PhysRep.860.1}.
Our study imply that these discrepancies might be attributed to the overlook of the shear interactions.

In the theoretical aspect, although stretch, momentum, and energy are conserved, no propagating sound modes with a finite sound velocity exist in the system.
This renders the normal-mode decomposition degenerate, causing the conventional description based on propagating sound modes to break down.
Moreover, in the long-time limit, the heat and sound modes remain strongly coupled without asymptotic separation,
in contrast to conventional 1D systems where modes asymptotically decouple-a behavior that provides the foundation for mesoscopic theories such as NFH.
The absence of mode decoupling therefore further challenges the applicability of these theoretical frameworks.
 Further studies are necessary to extend existing theories to such models.

\begin{acknowledgments}
This work was supported by the National Natural Science Foundation of China under Grant No. 12475044.
Computational resources were provided by the Physical Laboratory of High Performance Computing at Renmin University of China.
\end{acknowledgments}

\appendix

\section{The sound velocity in a lattice with both tension and shear forces}\label{svoftc}

In this appendix, we prove that sound modes are generally present in a one-dimensional
homogeneous momentum-conserving lattice with tension interactions.
The linearized Hamiltonian with both shear and tension interactions takes the form
\begin{align}
H = \sum_{i} \left[ \frac{\dot q_i^2}{2} + \frac{1}{2} (q_{i+1} + q_{i-1} - 2q_i)^2 + \frac{K}{2} (q_{i+1} - q_i)^2 \right],
\end{align}
Here $K$ denotes the relative strength of the tension interaction.
The equation of motion for the system reads
\begin{align}
\frac{d^2 q_i}{dt^2} = &- q_{i+2} + (4+K)q_{i+1} - (6+2K)q_i \nonumber\\
                       &+ (4+K)q_{i-1} - q_{i-2}.
\end{align}
Substituting the trial solution into the equation of motion:
\begin{align}
\frac{d^2 q_i}{dt^2} = -\omega_k^2 q_i = [  &-e^{i2k} +(4+K)e^{ik} - (6+2K) \nonumber\\
                       &+ (4+K)e^{-ik}  - e^{-i2k} ] q_i.
\end{align}
Further simplification yields
\begin{align}
&-\omega_k^2 = (8+2K)\cos k- 2\cos 2k - (6+2K).
\end{align}
So the dispersion relation reads
\begin{align}
\omega_k^2 = 4(4+K) \sin^2  \frac{k}{2}  - 4 \sin^2 k,
\end{align}
and thus the sound velocity
\begin{align}
v_s \equiv \lim_{k\rightarrow 0} \frac{d\omega_k}{dk} = \sqrt K.
\end{align}
The value is the same as a common linear lattice in which the shear interaction is absent.

\section{Renormalized phonon in the 1D nonlinear beam} \label{effph}

In this appendix, the effective phonon approach is applied to the 1D nonlinear beam with a general type of potential $V(x)=\frac K2 x^2+\frac\lambda4 x^4$.
The renormalized Hamiltonian reads
\begin{align}
  H_0 = \sum_{i=1}^{N} [\frac{1}{2} \dot{q}_i^2 + \frac{\eta^2}{2}(\Delta_{i+1} - \Delta_i)^2].
\end{align}
The partition function for the renormalized system reads
\begin{align}
  Z_0 =& \int e^{-\frac{1}{k_B T} H_0} d\vec{q}d\dot{\vec{q}} \nonumber\\
  =& \prod_{i=1}^{N} \int_{-\infty}^{\infty} \int_{-\infty}^{\infty} e^{-\frac{1}{ T} [\frac{1}{2} \dot{q}_i^2 + \frac{\eta^2}{2}(\Delta_{i+1} - \Delta_i)^2]} d{q_i}d\dot{{q}}_i \nonumber\\
  =& (\frac{\pi T}{\eta})^N.
\end{align}
The Boltzmann constant $k_{\rm B}$ has been set to unity.
The corresponding Helmholtz free energy
\begin{align}
  F_0 =  T \ln Z_0 = - N T \ln \frac{\pi T}{\eta} .
\end{align}
The free energy $F$ of the nonlinear lattice satisfies
\begin{align}
  F \leq F_0 + \langle H - H_0 \rangle_{H_0},
\end{align}
where $\langle \cdot \rangle_{H_0}$ denotes the ensemble average with respect to the canonical measure $e^{-\frac{1}{ T} H_0}$.
\begin{align}
  &\langle H - H_0 \rangle_{H_0}= \frac{\int (H - H_0)d\vec{q}d\dot{\vec{q}}}{Z_0} \nonumber\\
  =& \sum_{i=1}^{N} \frac{\int [\frac{K-\eta^2}{2}(\Delta_{i+1} - \Delta_i)^2 + \frac{\lambda}{4}(\Delta_{i+1} - \Delta_i)^4]e^{- \frac{\eta^2}{2T}(\Delta_{i+1} - \Delta_i)^2} d{q_i}}
  {\int e^{\frac{-\eta^2}{2T}(\Delta_{i+1} - \Delta_i)^2} d{q_i}} \nonumber\\
  =& \frac{N T}{4 \eta^4}(3\lambda T + 2K\eta^2 - 2\eta^4).
\end{align}
To find the value of $\eta$ that minimizes the upper bound of $F$, let
\begin{align}
  \frac{\partial(F_0 + \langle H - H_0 \rangle_{H_0})}{\partial \eta} =\frac{N  T}{ \eta^5} (\eta^4 - K\eta^2 - 3\lambda T) = 0.
\end{align}
The physically relevant root
\begin{align}
  \eta = \sqrt{\frac{K + \sqrt{K^2 + 12\lambda T}}{2}}.
\end{align}
The Eq.~(\ref{renomalDR}) is the special case for $K=\lambda=1$.

\setcounter{section}{1}
\setcounter{equation}{0}

\end{document}